\documentclass[conference]{IEEEtran}

\usepackage{cite}
\usepackage{amsmath,amssymb,amsfonts}
\usepackage{graphicx}
\usepackage{textcomp}
\usepackage[table]{xcolor}
\usepackage{booktabs}
\usepackage{multirow}
\usepackage{xspace}
\usepackage{soul}
\usepackage{url}

\title{Multimodal Retrieval-Augmented Generation for Brazilian Regulatory Documents: A Case Study with Multi-Hop, Table and Image Questions}

\author{\IEEEauthorblockN{Thiago B. Pereira, Hilário T. A. de Oliveira,\\ and Thiago M. Paixão}
\IEEEauthorblockA{\textit{Campus Serra} \\
\textit{Federal Institute of Espírito Santo}\\
Serra, Brazil \\
thiago.pereira@estudante.ifes.edu.br\\
\{hilario.oliveira,thiago.paixao\}@ifes.edu.br}
\and
\IEEEauthorblockN{Maria Laura P. V. Lima, Frederico L. Strey,\\ Elaine C. R. de Oliveira, and Frederico G. A. Comério}
\IEEEauthorblockA{\textit{Intelliway Tecnologia Ltda.}\\
Vitória, Brazil \\
\{maria.lima,frederico.strey,\\ elaine.oliveira,fred\}@intelliway.com.br}
}

\begin{document}
\maketitle

\begin{abstract}
Retrieval-augmented generation (RAG) is a natural approach for chatbots that answer questions about public regulations. Normative collections, however, constitute a particularly challenging domain because they usually combine running text with tables and figures, and their answers often depend on relations among acts spread across several documents. This paper investigates RAG for the regulatory documents of a Brazilian federal agency. We propose a pipeline that combines typed chunks with contextual descriptions, hybrid dense and sparse retrieval suited to the identifiers of normative acts, and an optional knowledge graph in which acronyms and full names of entities are unified. To evaluate the proposed pipeline, we developed a methodology to generate questions according to different user profiles and built a benchmark of 200 questions in Brazilian Portuguese, including multi-hop and multi-intent questions and questions that depend on tables and images. The proposed pipeline and RAG-Anything significantly outperformed four additional baselines in all metrics judged by an LLM, with the largest gaps on questions that depend on tables and on hard questions. Evidence from the knowledge graph did not significantly improve either pipeline.
\end{abstract}

\begin{IEEEkeywords}
Brazilian Portuguese, knowledge graph, multimodal, regulatory documents, retrieval-augmented generation
\end{IEEEkeywords}


\section{Introduction}
\label{sec:intro}

Governments are increasingly adopting artificial intelligence to automate and tailor the services they provide to citizens and companies~\cite{oecd2025governing}. In many agencies, answering their requests requires consulting extensive collections of normative acts, procedural manuals, and guidance documents. A Brazilian federal agency is a representative case: questions about eligibility, deadlines, rates, and procedures depend on ordinances, resolutions and decrees that are frequently amended, revoked or complemented by later acts. 

Chatbots based on Large Language Models (LLMs) are an attractive way to serve these requests, but LLMs may generate plausible yet incorrect statements~\cite{huang2025hallucination} and do not know the specific, and often recent, norms of each agency. Retrieval-Augmented Generation (RAG)~\cite{lewis2020rag} addresses these limitations by grounding each answer in passages retrieved from the document collection, and has become increasingly relevant in legal applications, where answers must be traced to precise passages of the source documents~\cite{pipitone2024legalbenchrag}.

Normative collections, however, pose challenges that naive RAG pipelines do not handle properly. First, the documents are heterogeneous: in addition to running text, they contain tables of rates, quotas, and deadlines; flowcharts of administrative procedures; and scanned pages. Many questions are answered precisely by these elements, so a pipeline must keep tables and figures retrievable, rather than breaking them apart or discarding their content. Second, answers often depend on relations among acts, agencies, and concepts spread across several documents, which retrieval by semantic similarity alone may not capture. Graph-based approaches such as GraphRAG~\cite{edge2024graphrag} and LightRAG~\cite{guo2024lightrag} organize the collection as a graph of entities and relations, and RAG-Anything~\cite{guo2025raganything} extends this idea to multimodal documents, processing tables, images, and equations with modality-specific components. Whether richer designs, with hybrid retrieval, reranking, and knowledge graphs, benefit a regulatory collection in Brazilian Portuguese when compared with simple semantic search, and at what cost, remains an open question.

Answering this question requires benchmarks that reflect the target domain. Popular question answering and RAG benchmarks are predominantly in English and built from encyclopedic or news content~\cite{yang2018hotpotqa,kwiatkowski2019nq, petroni2021kilt,chen2024rgb,tang2024multihoprag}, and resources for Brazilian regulations have only recently emerged~\cite{domingos2025brtaxqa,rubin2026cade}. Moreover, questions generated directly from documents tend to mention their structure (e.g., ``according to the table'') rather than resemble real users' questions, and rarely require combining passages or reading a table or an image, which masks differences between pipelines in these cases.

This work investigates a real-world case involving Brazilian Portuguese regulatory documents from a federal agency. We propose a RAG pipeline and compare it with RAG-Anything and four additional baselines based on semantic search and typed chunks on a benchmark built for this purpose. The proposed pipeline parses documents with a layout-aware parser~\cite{livathinos2025docling} into typed chunks of text, tables, images, and equations, describes non-textual chunks from their surrounding context, indexes all chunks in a hybrid dense and sparse index with reranking, and optionally adds evidence from a knowledge graph of the entities mentioned in the collection. To evaluate it, we developed a methodology for generating questions from a collection of relevant documents, accounting for different user profiles and encompassing single-hop, multi-hop, and multi-intent questions, with content that includes text, images, and tables. Based on this methodology, we created a benchmark consisting of 200 questions in Brazilian Portuguese.

The main findings of this paper are:

\begin{itemize}
\item The proposed pipeline and RAG-Anything significantly outperform the four additional baselines in all retrieval and generation metrics judged by an LLM, and show no statistically significant difference between them in these metrics.
\item The gap between these two groups is largest on questions that depend on tables and on hard questions, where the answer relevancy of the additional baselines falls to about 0.53 on average, against 0.89 to 0.93 for the proposed pipeline and RAG-Anything.
\item Adding evidence from the knowledge graph did not significantly improve any LLM-judged metric in either pipeline, which calls into question whether graph-based retrieval justifies its cost in our benchmark.
\end{itemize}

The remainder of this paper is organized as follows: Section~\ref{sec:related} reviews related work. Section~\ref{sec:proposed} describes the proposed pipeline, and Section~\ref{sec:dataset} the construction of the benchmark dataset. Section~\ref{sec:method} presents the experimental methodology, Section~\ref{sec:results} discusses the results, and Section~\ref{sec:conclusion} concludes the paper.


\section{Related Work}
\label{sec:related}

RAG architectures have been proposed and evaluated across various languages and domains, including the legal, healthcare, and industrial sectors \cite{Li2026RAGAgentSurvey}. This section discusses studies that apply RAG to documents and queries written in Brazilian Portuguese, as these are the focus of this paper. 

Many studies focus on evaluating embedding models and LLMs for use in the retrieval and generation modules of RAG-based systems. Medeiros and Oliveira~\cite{Medeiros2025EvalEmbeddingsLLMsRAG} evaluated both open-source and proprietary embedding models, such as Multilingual E5 and OpenAI models, in combination with LLMs from the Llama, Gemma, and Sabiá families. The experiments were conducted using three Brazilian Portuguese question-answering datasets (Pirá, FairytaleQA PT-BR, and SQuAD 2 PT-BR). The best results were achieved using Multilingual E5-large and Gemma 2 9B, based on metrics including ROUGE, BERTScore, and the faithfulness and relevance scores computed using an LLM-as-a-judge approach with the RAGAS framework.

Oliveira et al.~\cite{Oliveira2025ChatbotRAGPNLD} proposed a chatbot architecture that integrates the Rasa framework, used for handling frequently asked questions, with a RAG module based on institutional documents from the National Textbook and Teaching Material Program (PNLD), some of which are confidential. Excerpts retrieved from sensitive documents are routed to a local LLM, while other content may be processed by an online LLM. The authors compared BM25, variants of E5, OpenAI embeddings, and MiniLM-L12-v2 using 591 question-answer pairs, accounting for both the original questions and their paraphrased versions. They also evaluated the system's behavior when faced with out-of-domain queries and attempts at prompt injection. 

In the healthcare domain, Cunha et al.~\cite{Cunha2026RAGHospitalEval} developed a chatbot for a university hospital's regulatory documents, employing a hybrid retrieval strategy that combines BM25 and \textit{multilingual-e5-small} via \textit{Reciprocal Rank Fusion} (RRF). The study investigates an incremental context strategy, in which blocks of five excerpts are progressively added to the LLM input. Across 192 questions, comprising 74 synthetic questions and 118 questions crafted by experts, this strategy reduced token consumption by up to 88.68\% while maintaining or improving response quality in most cases. Navarro et al.~\cite{Navarro2025RAGPharma} introduced RagPharma, a chatbot that uses medication leaflets intended for healthcare professionals as its knowledge base. The authors observed that the system's performance was overestimated when evaluation questions were generated from the same documents used during retrieval. To circumvent this bias, they proposed a protocol involving two datasets, in which multiple-choice questions are generated from leaflets intended for patients. Using this protocol, which consists of 845 questions, the system achieved 81\% accuracy with the Mistral 7B model. Moura et al.~\cite{Moura2026RAGSintomas} investigated the effect of input language (Portuguese or English) on the 4B- and 27B-parameter variants of MedGemma across three medical datasets, both with and without RAG. The knowledge base consisted of question-answer pairs indexed using \textit{multilingual-e5-large}. The 4B variant performed worse in Portuguese, and RAG did not yield consistent gains for this model, even though the retrieved documents were high quality. 

Azevedo et al.~\cite{Azevedo2026LEME} introduced LEME, a Brazilian Portuguese assistant focused on Brazilian and international standards for healthcare and Responsible AI. It is built on a bilingual corpus of 63 official sources and uses a LangGraph agent that incorporates retrieval as a tool. The study compared BM25 (with and without query translation) against dense, multi-vector, and hybrid retrieval methods, using the BGE-m3 model, along with RRF. Evaluation was conducted using a corpus of 100 LLM-generated questions, encompassing multi-hop, comparative, and out-of-scope queries. The responses were assessed by two LLM-based judges. Comparative questions, which require retrieving excerpts from two separate documents, proved to be the most challenging for the retrieval methods.

Other approaches use knowledge graphs to represent relationships between entities and document segments that a semantic similarity search may not always retrieve. Oliveira et al.~\cite{Oliveira2026RAGCEMIG} proposed a GraphRAG pipeline applied to 203 normative resolutions from the Companhia Energética de Minas Gerais (CEMIG). The documents are represented as a graph in which nodes correspond to structural units (document, article, paragraph, and item), and edges represent compositional and normative relationships, such as modification and revocation. The structure is extracted using rules, while an LLM is employed solely to identify semantic relationships between documents. During retrieval, paths from the root to the leaves of the graph are reconstructed and semantically reranked before generation. Evaluation, conducted using RAGAS on 31 manually validated question-answer pairs, indicated strong performance for short questions but revealed difficulties with intermediate-length questions.

Rocha et al.~\cite{Rocha2026GraphRAGOntology} compared four generation strategies using a dataset of 312 geoscience-related questions in Brazilian Portuguese: an LLM-only approach, text-based RAG, GraphRAG, and a version of GraphRAG enriched with the GeoCore and GeoReservoir ontologies. In the latter strategy, entities extracted from the texts are mapped to concepts within these ontologies. While text-based RAG achieved the highest lexical overlap with the reference answers, the ontology-enriched version achieved the best results in correctness, completeness, and contextual recall. Similarly, Caldas et al.~\cite{Caldas2026SpecializingSMLsRAG} used the PetroKGraph knowledge graph, focused on the oil and gas domain, to generate fine-tuning data (via LoRA) for a small language model (Nous Hermes 2, 7B). For each question, the model is provided with ten candidate passages and must generate an answer based on the most relevant one, effectively replicating the generation phase of a RAG system. The questions were generated using templates organized into four levels of complexity, with the final level consisting of multi-hop questions. The fine-tuned model outperformed the base model by 20 percentage points in accuracy and also outperformed GPT-4o and GPT-4o Mini. In this work, the graph serves as a source of supervision for training rather than as a retrieval structure.

Freitas and Berton~\cite{Freitas2026MultimodalRAG} proposed a multimodal RAG system for industrial maintenance manuals in Brazilian Portuguese. Tables are extracted using PyMuPDF and serialized into Markdown for joint indexing with the text. Images are extracted and represented using OpenCLIP, while a graph, mapping equipment, components, and parts, is constructed using GPT-4o-mini and stored in Neo4j. In an evaluation involving 50 questions across four manuals, the best-performing configurations relied solely on text, or on a combination of text and tables, using OpenAI embeddings. Retrieval based exclusively on the graph proved insufficient, and hybrid fusion via RRF degraded response quality due to scale discrepancies between the combined scores. Images were not used during retrieval; the authors suggest using Vision-Language Models (VLMs) to describe these images as a direction for future work.

Table~\ref{tab:related} compares the works discussed with the present study, considering the application domain, how images and tables are handled during retrieval, the use of knowledge graphs, retrieval strategies, the inclusion of multi-hop questions in the evaluation, and the use of LLMs as judges. Most research in Brazilian Portuguese treats documents exclusively as text. Among the studies analyzed, only Freitas and Berton~\cite{Freitas2026MultimodalRAG} index tables, and none of them incorporate images into the retrieval process. Knowledge graphs are used in GraphRAG pipelines~\cite{Freitas2026MultimodalRAG,Rocha2026GraphRAGOntology} or as a source of supervision~\cite{Caldas2026SpecializingSMLsRAG}. However, the cost of constructing and querying these graphs is not weighed against the gains achieved compared to simpler pipelines evaluated on the same questions. Multi-hop questions are addressed only by Azevedo et al.~\cite{Azevedo2026LEME} and Caldas et al.~\cite{Caldas2026SpecializingSMLsRAG}. None of the evaluation datasets were specifically designed to isolate questions that require retrieving information from tables.

\begin{table*}[t]
\centering
\caption{Comparison of related works in Brazilian Portuguese and the proposed work. \checkmark: present; $\circ$: partial; $\times$: absent or not reported. Img.: images used in retrieval; Tab.: tables preserved and indexed; Hybrid: combination of more than one retrieval method; Rerank.: reordering of results after initial retrieval; Multi-hop: questions requiring the combination of multiple passages in the evaluation set; LLM-as-judge: metrics computed using an LLM as an evaluator.}
\label{tab:related}
\renewcommand{\arraystretch}{1.5}
\resizebox{\textwidth}{!}{%
\begin{tabular}{llccccccc}
\toprule
\textbf{Work} & \textbf{Domain} & \textbf{Img.} & \textbf{Tab.} & \textbf{GraphRAG} & \textbf{Hybrid} & \textbf{Rerank.} & \textbf{Multi-hop} & \textbf{LLM-as-judge} \\
\midrule
 Medeiros and Oliveira~\cite{Medeiros2025EvalEmbeddingsLLMsRAG} & General (public datasets) & $\times$ & $\times$ & $\times$ & $\times$ & $\times$ & $\times$ & \checkmark \\
Oliveira et al.~\cite{Oliveira2025ChatbotRAGPNLD} & Education (PNLD) & $\times$ & $\times$ & $\times$ & $\times$ & $\times$ & $\times$ & \checkmark \\
Cunha et al.~\cite{Cunha2026RAGHospitalEval} & Healthcare (hospital regulations) & $\times$ & $\times$ & $\times$ & \checkmark & $\times$ & $\times$ & \checkmark \\
Navarro et al.~\cite{Navarro2025RAGPharma} & Healthcare (medication leaflets) & $\times$ & $\times$ & $\times$ & $\times$ & $\times$ & $\times$ & $\times$ \\
Moura et al.~\cite{Moura2026RAGSintomas} & Healthcare (medical reasoning) & $\times$ & $\times$ & $\times$ & $\times$ & $\times$ & $\times$ & $\times$ \\
Azevedo et al.~\cite{Azevedo2026LEME} & Healthcare and Responsible AI & $\times$ & $\times$ & $\times$ & \checkmark & $\times$ & \checkmark & \checkmark \\
Oliveira et al.~\cite{Oliveira2026RAGCEMIG} & Legal (regulations) & $\times$ & $\times$ & \checkmark & $\times$ & \checkmark & $\times$ & \checkmark \\
Rocha et al.~\cite{Rocha2026GraphRAGOntology} & Geosciences & $\times$ & $\times$ & \checkmark & $\times$ & $\times$ & $\times$ & \checkmark \\
Caldas et al.~\cite{Caldas2026SpecializingSMLsRAG} & Oil and gas & $\times$ & $\times$ & $\circ$ & $\times$ & $\times$ & \checkmark & \checkmark \\
Freitas and Berton~\cite{Freitas2026MultimodalRAG} & Industrial maintenance & $\circ$ & \checkmark & \checkmark & \checkmark & $\times$ & $\times$ & $\times$ \\
\midrule
This work & Regulatory (Brazil) & \checkmark & \checkmark & \checkmark & \checkmark & \checkmark & \checkmark & \checkmark \\
\bottomrule
\end{tabular}%
}
\end{table*}

This work differs from previous studies in three respects. First, the proposed pipeline handles normative documents, comprising text, tables, images, and equations, by segmenting them into typed chunks. For non-textual elements, we generate descriptions based on the context in which they appear using VLMs. The retrieval process combines dense and sparse methods with reranking and allows incorporating evidence from a knowledge graph. Second, we compare the pipeline against RAG-Anything~\cite{guo2025raganything} and four other baselines based on semantic search and typed chunks, all evaluated using the same benchmark. Finally, the benchmark, which consists of 200 questions, was developed using a methodology that simulates various user profiles and includes single-hop, multi-hop, and multi-intent questions about the normative document collection of a Brazilian federal agency.


\section{Proposed Pipeline}
\label{sec:proposed}

\begin{figure*}[t]
\centering
\includegraphics[width=\textwidth]{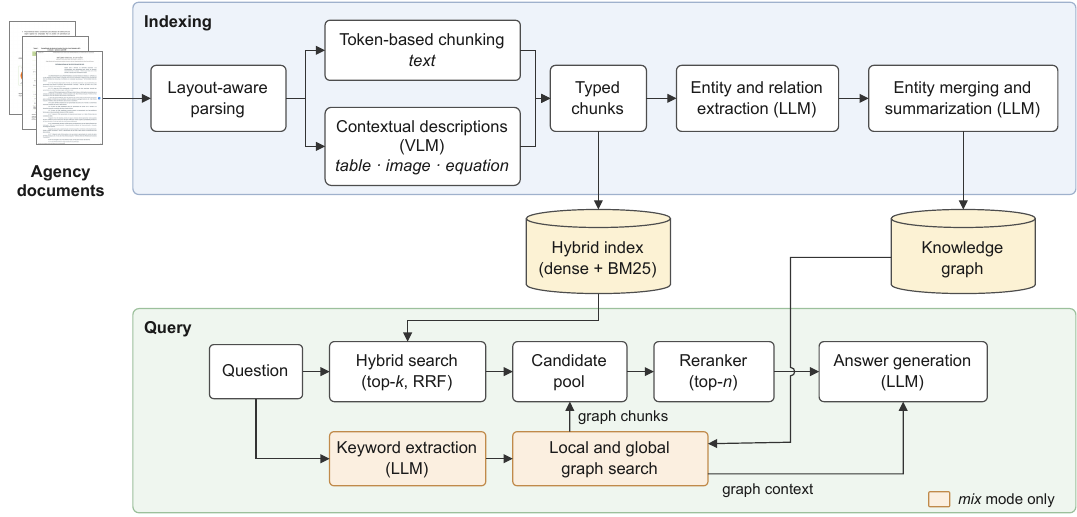}
\caption{Overview of the proposed pipeline. Shaded components are used only in the \emph{mix} retrieval mode.}
\label{fig:poc}
\end{figure*}

The proposed RAG pipeline is designed to answer questions about the regulatory documents of the agency. It is organized into two stages (Figure~\ref{fig:poc}): an indexing stage, which turns each document into typed chunks stored in a hybrid vector index and a knowledge graph, and a query stage, which retrieves and reranks evidence for the answer generator. The query stage supports two retrieval modes: \emph{naive}, based only on the hybrid index, and \emph{mix}, which adds evidence from the knowledge graph.

\paragraph{Document Parsing and Typed Chunks.} Documents are processed by Docling~\cite{livathinos2025docling}, a layout-aware parser that converts each document into a structured representation of its elements, such as section titles, paragraphs, lists, tables and figures with their captions. From this representation, the pipeline builds typed chunks instead of serializing every element into running text. Text is split into chunks of fixed token length with overlap, while each table, image, and equation becomes its own chunk.

\paragraph{Contextual Descriptions.} Non-textual chunks are not directly searchable, so each one receives a description generated by a vision-language model, Gemini 3.8 Flash. The prompt asks for a short summary and a detailed description of what the element represents and contains, such as the headers and key values of a table or the visible objects, text and diagrams of an image, and it includes the chunk's content, its caption and the text of the surrounding pages, so the description states what the element means in the document, not only what it contains. The description is the content indexed and later passed to the generator.

\paragraph{Hybrid Indexing.} Each chunk is indexed with two representations: a dense embedding from gemini-embedding-001 and a sparse BM25~\cite{robertson2009bm25} vector. At query time, both are searched, and the rankings are combined by RRF \cite{cormack2009rrf}, so that exact terms common in normative texts, such as act numbers and acronyms, are matched together with semantically related passages.

\paragraph{Knowledge Graph Construction.} In parallel, adapting the entity--relation extraction of LightRAG~\cite{guo2024lightrag}, Gemini 3.8 Flash extracts entities and relations from each chunk. The prompt fixes a vocabulary of entity types of the domain (laws, organizations, programs, taxes, locations, procedures, roles, products and documents) and asks for concise descriptions based only on the chunk. Entities and relations are stored in a graph database together with the identifiers of the chunks they come from. Acronyms are unified with their expanded forms using a list of domain aliases, so that mentions such as an acronym and the full name of an agency refer to the same node. Since an entity may be described differently across many chunks, its descriptions are accumulated during ingestion and consolidated at the end: entities with many descriptions are summarized by the same model, and the others are concatenated.

\paragraph{Query Processing.} In the \emph{naive} mode, the hybrid search returns $k$ candidate chunks, which are reordered by the Cohere rerank-5-pro cross-encoder; the top $n$ chunks that fit a token budget form the context given to the LLM generator. In the \emph{mix} mode, following LightRAG, the LLM first extracts two sets of keywords from the question, guided by a prompt with examples in Brazilian Portuguese: specific terms (low-level) and broad themes (high-level). Each set anchors a search over the graph through full-text matching of entity names; entities are ranked by how often they are mentioned, discounted by their number of connections, so that highly connected hub entities do not dominate. Chunks linked to the retrieved entities and not found by the hybrid search join the candidate pool before reranking. After the final chunks are selected, the subgraph around them is merged with the retrieved one, and its entities and relations are rendered as a separate graph context block appended to the prompt. The generator, also Gemini 3.8 Flash, is instructed to answer strictly from the provided context, which presents the graph block before the retrieved chunks, and to say so when the context is insufficient.


\section{Benchmark Construction}
\label{sec:dataset}

\begin{figure*}[t]
\centering
\includegraphics[width=\textwidth]{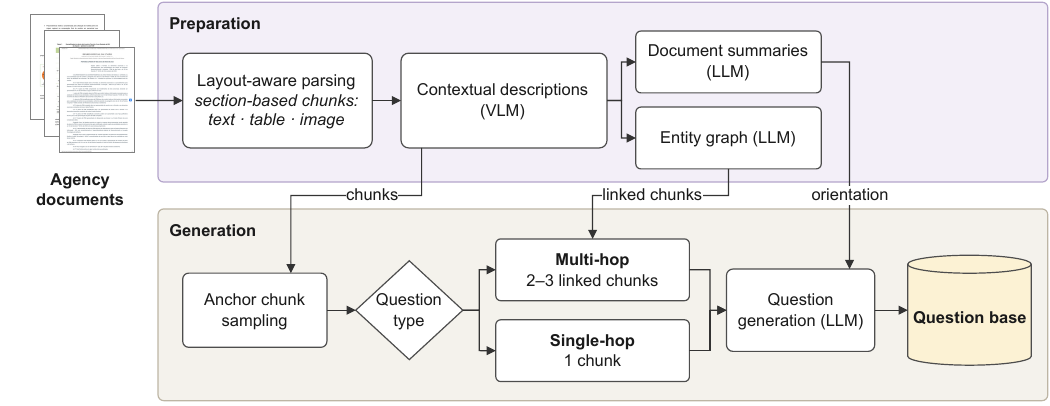}
\caption{Construction of the benchmark. Documents are parsed into typed chunks, which receive contextual descriptions and feed an entity graph and document summaries. Each question starts from an anchor chunk and is either single-hop or multi-hop, with linked chunks taken from the graph; summaries are given to the generator only as orientation.}
\label{fig:dataset}
\end{figure*}

To evaluate the pipelines under realistic conditions, the questions should resemble those asked by the agency's users, rather than generic questions about document content. The benchmark was therefore generated synthetically from the public documents used by the agency to answer requests from its users: normative acts (ordinances, resolutions and decrees), procedural manuals and frequently asked questions. This collection contains 108 documents, totaling 1,727 pages, many of which combine running text with tables, figures and formulas. To construct the benchmark, we applied a generation process implemented separately from the pipelines under evaluation (Figure~\ref{fig:dataset}).

\subsection{Source Preparation}
Documents are parsed into typed chunks: text is split by document structure, with each section forming a chunk, while each table and image forms its own chunk. Tables and images receive descriptions written by GPT-5-mini from their surrounding context. GPT-5-nano then extracts the entities mentioned in each chunk using the entity extractor in Ragas~\cite{es2024ragas} with a domain-specific prompt, forming an entity graph that links chunks within and across documents, and writes a summary of each document, which is given to the generator for orientation and never as evidence. This process builds on components of the same kind as those of the evaluated pipelines, namely typed chunks and VLM-generated descriptions of tables and images, so two measures limit shared bias: chunk boundaries follow the document structure rather than the fixed length used by the pipelines, so that the reference passages do not share them. The questions are generated with an LLM different from those used by the evaluated pipelines (Section~\ref{sec:method}).

\subsection{Question Generation}
Each question starts from an anchor chunk and is either \emph{single-hop}, answered by the anchor alone, or \emph{multi-hop}, combining the anchor with one or two other chunks. In a multi-hop question, the chunks are either linked by shared entities, and the question requires one fact from each of them, or they are chunks that the same user could plausibly consult together, preferably sharing entities, otherwise a theme or the source document, and the question gathers two or three independent doubts, each answered by one chunk (a \emph{multi-intent} question). Each question is written by an LLM in the voice of a persona (citizen, entrepreneur, auditor, or researcher) and at a target difficulty level, along with a reference answer and the passages that support it.

The generator prompt, written in Brazilian Portuguese, instructs the model to copy the passages that support the answer before writing the question; to write each question so that it can be understood without the source passages, naming the system, the program or the norm it refers to; and to avoid references to the structure of its source. Each question is also labeled with its intent, such as deadline, requirement, procedure, or condition or exception.

The difficulty levels are defined in the instructions given to the generator. Easy questions ask for information stated explicitly in a single passage, such as a definition, a date or a value in a table cell. Medium questions relate or compare information, for instance across passages or across the rows and columns of a table. Hard questions apply a rule to a concrete case described in the question, combine conditions and exceptions, or require aggregations, such as connecting a rule stated in the text with values from a table.

The final benchmark contains 200 questions in Brazilian Portuguese, generated with GPT-5.1: 60 single-hop and 140 multi-hop, 60 of which are multi-intent, distributed across the three difficulty levels (40 easy, 81 medium and 79 hard). Regarding the supporting chunks, 133 questions rely only on text, while 39 involve an image and 29 involve a table. The most frequent intent is condition or exception, and Table~\ref{tab:examples} shows examples.

\begin{table*}[t]
\centering
\footnotesize
\caption{Examples of questions from the benchmark, in the original Brazilian Portuguese with an English translation in italics.}
\label{tab:examples}
\begin{tabular}{>{\raggedright\arraybackslash}p{0.2\textwidth}>{\raggedright\arraybackslash}p{0.74\textwidth}}
\toprule
\textbf{Category} & \textbf{Question} \\
\midrule
Single-hop, hard; value or calculation; table &
Quantos códigos NCM são listados no total na relação de ex-tarifários apresentada para bens de capital e de informática e telecomunicações?\newline
\emph{How many NCM codes are listed in total in the list of ex-tarifários presented for capital goods and for information technology and telecommunications?} \\
\addlinespace
Multi-hop, easy; condition or exception; text &
Em que condição os produtos nacionais remetidos do estabelecimento industrial para lojas francas saem com isenção de tributos, tanto no regime de loja franca quanto no âmbito do IPI?\newline
\emph{Under what condition do domestic products shipped from the industrial establishment to duty-free shops leave with tax exemption, both under the duty-free shop regime and within the scope of the IPI (the federal tax on industrialized products)?} \\
\addlinespace
Multi-intent, hard; procedure and deadline; image &
No sistema de gestão de NF-e, se o PIN da nota já foi gerado e eu, como destinatário, quiser cancelar esse PIN recusando a NF-e, em que opções da tela eu preciso atuar (menu e botões) para fazer isso e registrar a justificativa, e até quantos dias depois da emissão eu ainda consigo recuperar essa NF-e caso a recusa tenha sido feita por engano?\newline
\emph{In the NF-e management system, if the invoice's PIN has already been generated and I, as the recipient, want to cancel that PIN by refusing the NF-e, which options on the screen do I need to use (menu and buttons) to do so and to record the justification, and up to how many days after issuance can I still recover that NF-e if the refusal was made by mistake?} \\
\bottomrule
\end{tabular}
\end{table*}


\section{Experimental Methodology}
\label{sec:method}

This section describes the baselines and the evaluation metrics. All pipelines are evaluated on the benchmark built in Section~\ref{sec:dataset}.

\subsection{Baselines}

\subsubsection{Naive RAG Baselines}
In the naive RAG baseline, each document in the collection is first processed with Docling, which generates a Markdown representation of the text while separating images, tables, and equations into individual elements. The Markdown text is split into chunks of up to 1,000 characters, with a 200-character overlap, using a recursive character-based splitter. Non-textual elements are represented by textual descriptions previously generated by the Qwen3-VL-235B-A22B model. For images, this description serves as the representation used for indexing. For tables, two components are combined: the textual description and the original content serialized in Comma-Separated Values (CSV) format. For equations, the textual description accompanying each expression is used. Elements lacking a description, or those with very brief descriptions, are discarded.

Both text chunks and non-textual elements are indexed within a single dense vector collection. During retrieval, the user's question is converted into a vector, and the ten most similar chunks are retrieved, regardless of type. These retrieved chunks are concatenated to form the context, which is then inserted into a prompt template, along with the user's question and an instruction to base the response exclusively on the provided chunks. The LLM generates the final answer using a temperature setting of $0.1$ and a limit of $256$ tokens.

Based on this RAG pipeline, four baselines were developed by combining two embedding models (bge-m3 and Qwen3-4B) and two LLMs (Gemma 3 12B and Qwen3-235B-A22B). These baselines differ from the proposed pipeline and RAG-Anything in the embedding model, the generator, the text splitting and the absence of a reranker.

\subsubsection{RAG-Anything Baseline}
An open-source multimodal RAG framework~\cite{guo2025raganything}. Documents are parsed with MinerU~\cite{wang2024mineru}, and text, tables, images and equations are processed by modality-specific processors before being inserted into a knowledge graph and a vector index. It is evaluated in its \emph{naive} mode, which retrieves chunks by vector similarity, and in its \emph{mix} mode, which combines chunk retrieval with entities and relations from the graph. Unlike the proposed pipeline, it relies solely on dense retrieval for chunks, matches query keywords against vector representations of entities and relations, and merges entities only when their names coincide.

The components shared by the proposed pipeline and RAG-Anything were aligned: both split the text into chunks of 1,200 tokens with an overlap of 100 tokens, use the same embedding model (gemini-embedding-001) and reranker (Cohere rerank-5-pro), retrieve $k = 30$ candidates and keep the top $n = 10$, with a context budget of about 30,000 tokens, and generate answers with Gemini 3.8 Flash at temperature $0$, the same model used during indexing for descriptions and graph extraction.

\subsection{Evaluation Metrics}

Each pipeline receives the 200 questions and returns, for each one, the generated answer and the contexts it retrieved; in the \emph{mix} mode, the graph context is included as an additional context. The retrieval module is evaluated on three metrics:

\begin{itemize}
\item \emph{Contextual precision}: whether relevant contexts are ranked above irrelevant ones.
\item \emph{Contextual recall}: the fraction of the reference answer that can be attributed to the retrieved contexts.
\item \emph{Correct document}: whether the retrieved chunks include at least one of the documents that supported the question, computed as a binary indicator for each question.
\end{itemize}

The generation module is evaluated on four metrics:
\begin{itemize}
\item \emph{Answer relevancy}: whether the generated answer addresses the question.
\item \emph{Faithfulness}: the fraction of claims in the generated answer that do not contradict the retrieved contexts.
\item \emph{ROUGE-L}: the F1 score of the longest common subsequence of words between the generated answer and the reference answer~\cite{lin2004rouge}.
\item \emph{BERTScore F1}: the similarity between the generated answer and the reference answer computed from contextual token embeddings~\cite{zhang2020bertscore}.
\end{itemize}

Contextual precision, contextual recall, answer relevancy and faithfulness are computed with the DeepEval framework~\cite{ip2025deepeval}, using GPT-5.4-mini as a judge. ROUGE-L and BERTScore F1 compare the answer directly with the reference text, without an LLM, and therefore measure lexical and semantic overlap rather than factual correctness.

To assess the statistical significance of differences between the evaluated pipelines, a non-parametric analysis was conducted for each metric, based on scores across the 200 benchmark questions. Initially, the Friedman test was applied, with the questions treated as blocks. $p$-values were adjusted using the Holm correction across the metrics, and Kendall’s $W$ coefficient was used as a measure of effect size. For metrics showing significant differences after this correction, \emph{post hoc} comparisons were performed between all pairs of pipelines using the two-tailed paired Wilcoxon test, with null differences handled via the Pratt method. The $p$-values from these comparisons were adjusted using the Holm correction within each metric, with a significance level of $0.05$.


\section{Results and Discussion}
\label{sec:results}

\begin{table}[t]
\centering
\footnotesize
\setlength{\tabcolsep}{4pt}
\caption{Overall results of the retrieval module (mean $\pm$ standard deviation over the 200 questions). \emph{Ours} denotes the proposed pipeline. The best mean in each column is in bold. $\dagger$ marks a significant difference from Ours (\emph{naive}), according to the Wilcoxon test with adjusted $p<0.05$, not computed for the correct document, which is binary per question.}
\label{tab:overall-retrieval}
\resizebox{\columnwidth}{!}{%
\begin{tabular}{lccc}
\toprule
\textbf{Pipeline} & {\bfseries\shortstack{Contextual\\precision}} & {\bfseries\shortstack{Contextual\\recall}} & {\bfseries\shortstack{Correct\\document}} \\
\midrule
bge-m3 + Gemma 3 12B & 0.784$^\dagger$\,{\scriptsize $\pm$0.239} & 0.828$^\dagger$\,{\scriptsize $\pm$0.291} & 0.905\,{\scriptsize $\pm$0.294} \\
bge-m3 + Qwen3-235B & 0.775$^\dagger$\,{\scriptsize $\pm$0.243} & 0.868$^\dagger$\,{\scriptsize $\pm$0.253} & 0.905\,{\scriptsize $\pm$0.294} \\
Qwen3-4B + Gemma 3 12B & 0.773$^\dagger$\,{\scriptsize $\pm$0.218} & 0.869$^\dagger$\,{\scriptsize $\pm$0.255} & 0.930\,{\scriptsize $\pm$0.256} \\
Qwen3-4B + Qwen3-235B & 0.778$^\dagger$\,{\scriptsize $\pm$0.220} & 0.876$^\dagger$\,{\scriptsize $\pm$0.243} & 0.930\,{\scriptsize $\pm$0.256} \\
RAG-Anything (\emph{naive}) & 0.874\,{\scriptsize $\pm$0.160} & 0.965\,{\scriptsize $\pm$0.138} & 0.970\,{\scriptsize $\pm$0.171} \\
RAG-Anything (\emph{mix}) & 0.887\,{\scriptsize $\pm$0.145} & \textbf{0.977}\,{\scriptsize $\pm$0.111} & \textbf{0.995}\,{\scriptsize $\pm$0.071} \\
Ours (\emph{naive}) & 0.880\,{\scriptsize $\pm$0.171} & 0.963\,{\scriptsize $\pm$0.160} & 0.975\,{\scriptsize $\pm$0.157} \\
Ours (\emph{mix}) & \textbf{0.892}\,{\scriptsize $\pm$0.142} & \textbf{0.977}\,{\scriptsize $\pm$0.125} & 0.970\,{\scriptsize $\pm$0.171} \\
\bottomrule
\end{tabular}%
}
\end{table}

\begin{table}[t]
\centering
\footnotesize
\setlength{\tabcolsep}{4pt}
\caption{Overall results of the generation module (mean $\pm$ standard deviation over the 200 questions). \emph{Ours} denotes the proposed pipeline. The best mean in each column is in bold. $\dagger$ marks a significant difference from Ours (\emph{naive}), according to the Wilcoxon test with adjusted $p<0.05$.}
\label{tab:overall-generation}
\resizebox{\columnwidth}{!}{%
\begin{tabular}{lcccc}
\toprule
\textbf{Pipeline} & {\bfseries\shortstack{Answer\\relevancy}} & \textbf{Faithfulness} & \textbf{ROUGE-L} & {\bfseries\shortstack{BERTScore\\F1}} \\
\midrule
bge-m3 + Gemma 3 12B & 0.635$^\dagger$\,{\scriptsize $\pm$0.449} & 0.619$^\dagger$\,{\scriptsize $\pm$0.457} & 0.279$^\dagger$\,{\scriptsize $\pm$0.242} & 0.691$^\dagger$\,{\scriptsize $\pm$0.144} \\
bge-m3 + Qwen3-235B & 0.674$^\dagger$\,{\scriptsize $\pm$0.450} & 0.641$^\dagger$\,{\scriptsize $\pm$0.457} & 0.297$^\dagger$\,{\scriptsize $\pm$0.253} & 0.700\,{\scriptsize $\pm$0.147} \\
Qwen3-4B + Gemma 3 12B & 0.616$^\dagger$\,{\scriptsize $\pm$0.458} & 0.644$^\dagger$\,{\scriptsize $\pm$0.461} & 0.276$^\dagger$\,{\scriptsize $\pm$0.242} & 0.687$^\dagger$\,{\scriptsize $\pm$0.143} \\
Qwen3-4B + Qwen3-235B & 0.684$^\dagger$\,{\scriptsize $\pm$0.442} & 0.666$^\dagger$\,{\scriptsize $\pm$0.451} & 0.313$^\dagger$\,{\scriptsize $\pm$0.245} & 0.707\,{\scriptsize $\pm$0.143} \\
RAG-Anything (\emph{naive}) & 0.918\,{\scriptsize $\pm$0.158} & \textbf{0.953}\,{\scriptsize $\pm$0.127} & 0.324$^\dagger$\,{\scriptsize $\pm$0.117} & 0.734$^\dagger$\,{\scriptsize $\pm$0.036} \\
RAG-Anything (\emph{mix}) & 0.919\,{\scriptsize $\pm$0.152} & 0.940\,{\scriptsize $\pm$0.120} & 0.299$^\dagger$\,{\scriptsize $\pm$0.111} & 0.728$^\dagger$\,{\scriptsize $\pm$0.036} \\
Ours (\emph{naive}) & \textbf{0.934}\,{\scriptsize $\pm$0.117} & 0.932\,{\scriptsize $\pm$0.135} & \textbf{0.393}\,{\scriptsize $\pm$0.134} & \textbf{0.750}\,{\scriptsize $\pm$0.041} \\
Ours (\emph{mix}) & 0.927\,{\scriptsize $\pm$0.140} & 0.919\,{\scriptsize $\pm$0.151} & 0.380$^\dagger$\,{\scriptsize $\pm$0.130} & 0.745$^\dagger$\,{\scriptsize $\pm$0.040} \\
\bottomrule
\end{tabular}%
}
\end{table}

\subsection{Comparison between Pipelines}
Table~\ref{tab:overall-retrieval} reports contextual precision, contextual recall and correct document for the retrieval module, and Table~\ref{tab:overall-generation} reports answer relevancy, faithfulness, ROUGE-L and BERTScore F1 for the generation module. The pipelines fall into two clearly separated groups. The proposed pipeline and RAG-Anything reach contextual precision between 0.87 and 0.89 and contextual recall between 0.96 and 0.98, against at most 0.78 and 0.88 for the four additional baselines. At the document level, they retrieve at least one chunk of a source document for 97.0\% to 99.5\% of the questions, against 90.5\% to 93.0\% for the baselines. The gap is larger in generation: answer relevancy and faithfulness stay above 0.91 for the proposed pipeline and RAG-Anything and between 0.62 and 0.68 for the baselines. In the four metrics judged by an LLM, all these differences are significant. The standard deviations of the additional baselines, close to 0.45 in answer relevancy and faithfulness, indicate that their scores are concentrated at the extremes.

Between the proposed pipeline and RAG-Anything, the differences in contextual precision, contextual recall, faithfulness and answer relevancy are below 0.04 and not significant in any combination of modes. The proposed pipeline differs from RAG-Anything only in how close its answers are to the reference answers, with significantly higher ROUGE-L (0.38 to 0.39 against 0.30 to 0.32) and BERTScore F1 (0.75 against 0.73). It is also the only one of the two whose ROUGE-L is significantly higher than that of all four additional baselines. Since both metrics measure overlap with the reference text rather than factual correctness, this result indicates that the proposed pipeline reproduces the content of the reference answers more closely, but not necessarily that its answers are more correct. Moreover, the answers of the proposed pipeline are shorter and closer in length to the reference answers than those of RAG-Anything, which favors metrics based on F1 overlap.

\subsection{Effect of the Knowledge Graph}
Adding evidence from the knowledge graph did not significantly change any metric judged by an LLM, in either pipeline. In both, the \emph{mix} mode changed contextual precision by less than 2 p.p. (0.880 to 0.892 in the proposed pipeline and 0.874 to 0.887 in RAG-Anything) and lowered ROUGE-L and BERTScore F1 with respect to the \emph{naive} mode.

Multi-hop questions, which combine facts from different chunks, are where the graph should be most useful. On the 80 multi-hop questions that require one fact from each chunk, the \emph{mix} mode raised contextual recall from 0.96 to 0.98 in both pipelines and contextual precision from 0.88 to 0.90 in the proposed pipeline. This retrieval gain, however, did not reach the answers: answer relevancy remained at about 0.91 in both modes, and faithfulness was slightly lower in the \emph{mix} mode (0.94 to 0.92 in the proposed pipeline and 0.95 to 0.94 in RAG-Anything). Since the graph context adds text to the prompt, these results do not support graph-based retrieval as a default for this collection.

\subsection{Modality and Difficulty}
On the questions that require a table, most of which also rely on text chunks, the proposed pipeline and RAG-Anything reach answer relevancy between 0.90 and 0.93, against 0.46 to 0.60 for the additional baselines. The difference, 0.39 on average (0.91 against 0.53), is larger than the 0.27 observed over all questions. Since all pipelines represent tables as chunks of their own, this difference cannot be attributed to how tables are represented, and the experiments do not isolate which of the remaining factors (embedding model, generator and reranking) explains it. On the questions that require an image, the difference is 0.27 (0.90 against 0.63), equal to the overall one. Given the size of these groups, these differences should be read as tendencies.

Difficulty has a similar effect. For the additional baselines, answer relevancy decreases on average from 0.81 on easy questions to 0.70 on medium and 0.53 on hard ones, while the proposed pipeline and RAG-Anything remain between 0.89 and 0.95 at all levels.


\section{Conclusion}
\label{sec:conclusion}

This work investigated retrieval-augmented generation for the regulatory documents of a Brazilian federal agency, a collection that combines running text with tables and figures and whose answers often depend on relations among normative acts. We proposed a pipeline that builds typed chunks with contextual descriptions, retrieves them through a hybrid index with reranking, and can add evidence from a knowledge graph. To enable this investigation, we built a benchmark of 200 questions in Brazilian Portuguese that simulates the questions of different user profiles, including multi-hop and multi-intent questions and questions that depend on tables and images.

The proposed pipeline and RAG-Anything significantly outperformed the four additional baselines in all metrics judged by an LLM, and the gap widened on questions that depend on tables and on hard questions. Since the baselines also differ in the embedding model, the generator, and the absence of a reranker, the experiments do not isolate the effect of any of these factors. The proposed pipeline showed no significant difference from RAG-Anything in retrieval quality, faithfulness or answer relevancy. Evidence from the knowledge graph raised contextual recall from 0.96 to 0.98 on multi-hop questions in both pipelines. Nonetheless, this was not accompanied by higher answer relevancy or faithfulness in either pipeline, which, since the graph context adds text to the prompt, does not support graph-based retrieval as a default for this collection.

These conclusions are subject to limitations. The benchmark was generated by an LLM, and its generation process builds on typed chunks and VLM descriptions of tables and images, as do all the evaluated pipelines, so the results may not extend to pipelines that do not use them. Most metrics rely on an LLM judge, and the breakdown by modality involves small groups.

Future work includes isolating the effect of the reranker through ablations, evaluating the pipelines on questions written by real users, such as those received by the agency, complementing the automatic metrics with human evaluation, and measuring the cost and latency of each pipeline. We also intend to investigate graph representations that capture the temporal relations among norms, such as amendments and revocations, which may benefit questions about which rule is currently in force, and to extend the evaluation to other regulatory collections.

\section*{Acknowledgment}
This work was supported by Finep (Financiadora de Estudos e Projetos) and the Brazilian Ministry of Science, Technology and Innovation (MCTI), with resources from the National Fund for Scientific and Technological Development (FNDCT), under grant agreement No. 03.24.0580.00 (Ref. 1867/24).

\bibliographystyle{IEEEtran}
\bibliography{references}

\end{document}